\documentclass[twocolumn]{aastex701}

\usepackage{graphicx} 
\usepackage{amsmath, amssymb}
\usepackage{natbib}

\def\apjl{The Astrophysical Journal Letter}
\def\apjs{The Astrophysical Journal Supplement}

\def\aap{Astronomy and Astrophysics}

\begin{document}
\title{Cosmic Rays from High-z Massive Halos}

\author[orcid=0000-0002-9239-323X,sname='Huang']{Zhi-Qiu Huang}
\affiliation{Department of Earth and Planetary Science,
The University of Tokyo, 7-3-1 Hongo, Bunkyo-ku,
Tokyo 113-0033, Japan}
\email[show]{zhiqiu.huang@eps.s.u-tokyo.ac.jp}  

\author[orcid=0000-0002-2387-0151,gname=Yutaka, sname='Ohira']{Yutaka Ohira} 
\affiliation{Department of Earth and Planetary Science,
The University of Tokyo, 7-3-1 Hongo, Bunkyo-ku,
Tokyo 113-0033, Japan}
\email[show]{y.ohira@eps.s.u-tokyo.ac.jp}

\begin{abstract}
The impacts of cosmic rays (CRs) on cosmological evolution at the early universe are still an open question. These first-generation CRs are proposed to heat up and ionize intergalactic medium (IGM) and generate magnetic fields in large scales. In this work, we investigate  CR acceleration by accretion shocks in massive dark matter halos at the redshift of $\sim 10$, where the cooling of shocked thermal gas can be ignored. The maximum accelerated energies of both electrons and protons are discussed. A potential detectable X-ray emission is expected, which is produced by inverse-Compton scattering between CR electrons and cosmic microwave background photons. These X ray could heat the IGM.
Only CR protons with energy close to the maximum energy could escape into the IGM, whose cooling timescales due to collision with thermal particles are longer than the age of the universe at high redshift. Although two body scattering with these CRs can hardly heat up IGM, collective processes of CRs in IGM could efficiently heat IGM.
\end{abstract}


\section{Introduction}
Nonthermal particles such as cosmic rays (CRs) are ubiquitous in the current universe. 
They play a crucial role on various scales, including planet formation, star formation, and galactic evolution.
James Webb Space Telescope (JWST) has recently provided observational insights into star formation and galaxy evolution in the early universe at redshifts of $z\sim10$. 
Consequently, interest in astrophysical phenomena in the early universe has grown significantly over the recent years.
In contrast, the nature of the nonthermal aspect in the early universe remains unexplored. 

In \citet{2019PhRvD.100f1301O}, we proposed that even if the magnetic field in the early universe is negligible, the first CRs are accelerated through  magnetic fields generated by collisionless shocks driven by supernova explosions of the first stars. 
The first star is expected to be formed within a dark matter (DM) halo with the mass of $10^6 M_{\odot}$ at $z \sim 20$ \citep{2003ApJ...592..645Y}. 
Furthermore, it has been shown that the first CRs can escape into the intergalactic medium (IGM) \citep{2019PhRvD.100f1301O}. 
Escaping CRs can ionize or heat the IGM during their propagation in IGM \citep{2015MNRAS.454.3464S, 2017MNRAS.469..416L, 2023MNRAS.523.3671Y}, 
and generate seeds of magnetic fields that fill the present universe \citep{2011ApJ...729...73M, 2022MNRAS.515.5467Y,
2020ApJ...896L..12O, 2021ApJ...911...26O}. 
If the feedback from CRs on the gas in the early universe is sufficiently strong, it is expected to influence the evolution of the first galaxies \citep{2019A&A...626A..85O, 2026arXiv260724461O}.

After the supernova explosion of the first star, CRs are considered to be accelerated at shocks from two astrophysical objects: 
supernovae in the first galaxies and accretion shocks in massive DM halos. 
In structures exhibiting the same amplitude of a density  fluctuation, smaller structures are decoupled from cosmic expansion and undergo gravitational collapse initially. 
Subsequently, a similar process occurs in larger structures.
In regions where the amplitude of density fluctuations is significant, gravitational collapse can occur rapidly, even for large-sized structures. 
When a baryon gas accreting at supersonic speeds collides with gas that has already accumulated at the bottom of the DM halo, accretion shocks are formed around the virial radius.
If the mass of the DM halo is not sufficiently large, the shocked gas cools and forms a primordial galaxy at its center. 
It has been assumed that CRs are accelerated by supernova explosions within the galaxy in the early universe \citep{2018MNRAS.481..666O, 2019MNRAS.484.1645O}. However, it remains unclear whether CR can be accelerated and escape into the IGM and how much energy CRs are accelerated to.
Furthermore, the accretion flow has a complex structure, and the accretion shock shrinks towards the outer edge of the galaxy from the virial radius. 
Due to the complexity of the system, a careful and detailed analysis is required to understand whether CRs can be accelerated there and whether they can escape into the IGM.

In this work, we focus on particle acceleration at accretion shocks in massive DM halos at the early universe (prior to reionization, $z \gtrsim 7$), where the cooling of the shocked thermal gas can be ignored and the accretion shock is located around the virial radius. 
In this system, once the CRs can escape from the acceleration region, they will be able to reach the IGM directly.
We study their abilities to accelerate particles as well as their potential observational features. 
Taking the cooling effect and the escape into consideration, the maximum accelerated energies of protons and electrons are investigated under the assumption of different types of diffusion. 
Based on our calculations, leptonic X-ray emissions produced by the accretion shock of massive halos can be detected. 
We also show that only protons with the highest energy can escape into IGM while low-energy particles are confined within the shock, 
implying that CRs accelerated by accretion shocks in the massive DM halo are inefficient to heat IGM through Coulomb and ionization heating. 

The cosmological parameters are adopted as follows: $\Omega_{\rm m} = 0.308 , \Omega_{\Lambda} = 0.692, \Omega_{\rm b} = 0.0481$ and $h=0.7$ where $H_0=100h\ {\rm km \,s^{-1}\,Mpc^{-1}}$ \citep{2014A&A...571A..20P, 2013ApJS..208...19H}.

This paper is organized as follows. In Section~\ref{section:shock} we surmmarize the physical properties of accretion shocks in  massive halos as particle accelerators. In Section~\ref{section:Emax} the maximum achievable proton and electron energies are studied. The leptonic emissions radiated by accelerated electrons and the impact on the IGM of protons are described in Section~\ref{section:IC} and Section~\ref{section:IGM}. We give our final conclusions in Section~\ref{section:conclusion}.

\section{Physical conditions of accretion shocks}
\label{section:shock}
The collapsing DM halos reach virial equilibrium, forming the accretion shock in the baryon flow. The virial radius, shock velocity, and temperature in the shocked (virialized) region of the DM halo that is formed at the redshift of $z$ with the mass of $M_{\rm halo}$ can be expressed as \citep{2001PhR...349..125B}
\begin{equation}
\begin{aligned}
R_{\mathrm{vir}} ={}&
7.84\ h^{-1} \, \text{kpc}
\left(\frac{M_{\rm halo}}{10^{11} \, h^{-1} M_\odot}\right)^{1/3} \\
&\left[\frac{\Omega_m}{\Omega_m^z}
\frac{\Delta_c}{18\pi^2}\right]^{-1/3}
\left(\frac{1+z}{10}\right)^{-1}.
\end{aligned}
\label{eq:r_vir}
\end{equation}

\begin{equation}
\begin{aligned}
V_{\rm sh} = {}& 
234 \, \text{km}\,\text{s}^{-1}
\left(\frac{M_{\rm halo}}{10^{11} \, h^{-1} M_\odot}\right)^{1/3}
\left[\frac{\Omega_m}{\Omega_m^z} \frac{\Delta_c}{18\pi^2}\right]^{1/6}\\
&\left(\frac{1+z}{10}\right)^{1/2},
\end{aligned}
\label{eq:V_c}
\end{equation}

\begin{equation}
\begin{aligned}
T_{\mathrm{vir}} = {}&
1.98 \times 10^6\, \text{K}
\left(\frac{\mu}{0.6}\right)
\left(\frac{M_{\rm halo}}{10^{11} \, h^{-1} M_\odot}\right)^{2/3}\\
&\left[\frac{\Omega_m}{\Omega_m^z} \frac{\Delta_c}{18\pi^2}\right]^{1/3}\left(\frac{1+z}{10}\right).
\end{aligned}
\label{eq:T_vir}
\end{equation}
$\Delta_c = 18 \pi^2 + 82d - 39d^2$ \citep{1998ApJ...495...80B} where $d \equiv \Omega_m^z - 1$ with
\begin{equation}
\Omega_m^z = 
\frac{\Omega_m (1+z)^3}{\Omega_m (1+z)^3 + \Omega_\Lambda + \Omega_k (1+z)^2}.
\label{eq:Omega_m_z}
\end{equation}

The prerequisite for ionization that the shock acceleration works in the early universe is not well understood, although a plasma kinetic simulation showed that the shock acceleration works even in a partially ionized medium in the current universe \citep{2012ApJ...758...97O, 2013PhRvL.111x5002O, 2016ApJ...817..137O, 2016ApJ...827...36O}. 
In this work, complete ionization is required as a stringent condition for the shock acceleration. 
However, in the early universe prior to reionization ($z \gtrsim 7$), IGM remains mostly neutral due to the absence of sufficient stellar radiation and CR heating. To pre-ionize the accretion flow, the critical shock velocity should reach $\sim$ 220 $\rm km \, s^{-1}$ \citep{2011Ap&SS.335..345D}, setting up a lower mass limit for {\rm DM} halos $M_{\rm crit}$ which can accelerate CRs, i.e., $V_{\rm sh}(M_{\rm crit})= 220$ km/s. 
From Eq. (\ref{eq:V_c}), the critical mass is given by
\begin{equation}
\begin{aligned}
M_{\rm crit} ={}&
8.31\times 10^{10}\ h \ M_\odot \left(\frac{V_{\rm sh}}{220 \, {\rm km\ s}^{-1}}\right)^{3}\\
&\left[\frac{\Omega_m}{\Omega_m^z} \frac{\Delta_c}{18\pi^2}\right]^{-1/2}
\left(\frac{1+z}{10}\right)^{-3/2}
\end{aligned}
\label{eq:m_c}
\end{equation}

The shocked gas within the DM halos subsequently cools through radiative processes. Assuming that bremsstrahlung radiation dominates the cooling process, the related cooling timescale of the shocked gas is \citep{1993sfu..book.....P}

\begin{equation}
    t_{\rm cool} = 8 \times 10^7 \, {\rm {yr}} \, \left( \frac{n_{\rm p}}{0.1 \, \rm {cm^{-3}}} \right)^{-1} \left( \frac{T_{\rm vir}}{10^6 \, \rm K} \right)^{1/2}.
    \label{eq:t_cool_gal}
\end{equation}
$n_{\rm p} = \frac{3M_{\rm halo}}{4\pi \mu m_{\rm p} R_{\rm vir}^3}\frac{\Omega_{\rm b}}{\Omega_{\rm m}}$ is the average number density of the gas inside the DM halo.
\begin{figure}
    \centering
    \includegraphics[width=1.0\linewidth]{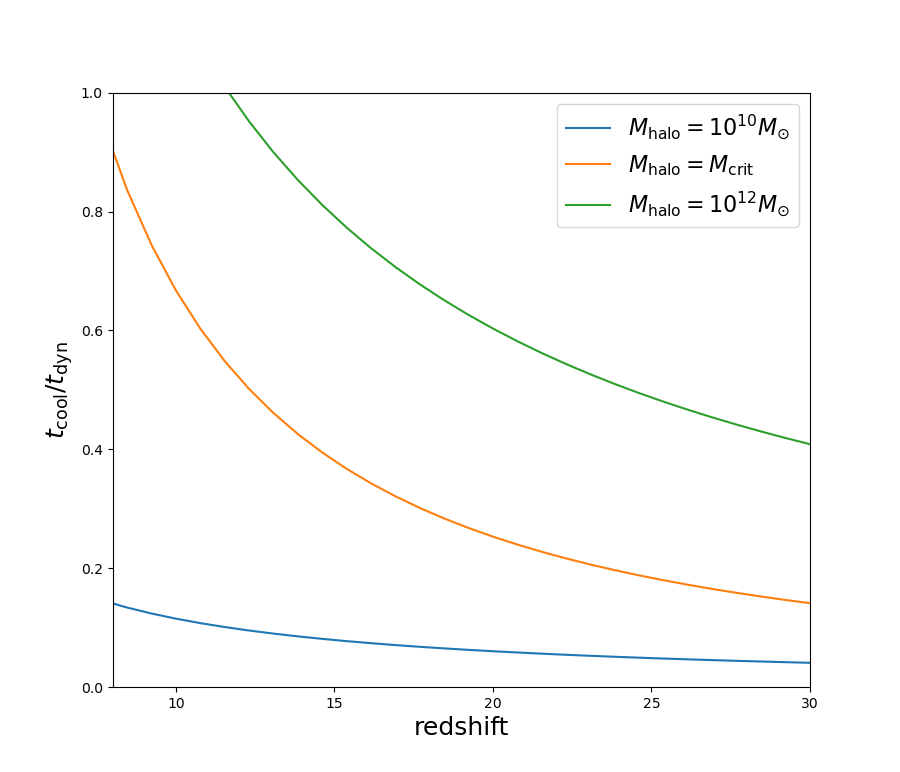}
    \caption{Comparison between the gas cooling timescale $t_{\rm cool}$ and their dynamical timescale $t_{\rm dyn}$ of DM halos with different masses. For DM halos that we are interested in this paper ($M_{\rm halo} \ge M_{\rm crit}$ at $z\lesssim 10$), the gas inside the DM halo has not cooled down sufficiently and hence the accretion shock is formed at the viral radius}.
    \label{fig:tcool_tage}
\end{figure}

Fig.~\ref{fig:tcool_tage} shows the comparison between the cooling time, $t_{\rm cool}$, and the dynamical timescale of halos with various masses, $t_{\rm dyn}(z) = 1/\sqrt{G \bar{\rho}_{\rm halo}}$, where $\bar{\rho}_{\rm halo} = 3M_{\rm halo}/4\pi R_{\rm vir}^3$ is the mean mass density of the DM halo. For halos with $M_{\rm halo} \gtrsim M_{\rm crit}$ at $z \lesssim 10$, their cooling timescale is comparable to or larger than their dynamical time. Hence, cooling can be ignored, so that galaxies have not formed yet at the center of these halos, and the surrounding accretion shocks are the only site for particle acceleration. 
On the other hand, for $M_{\rm halo} \ll M_{\rm crit}$ or $M_{\rm halo} \gtrsim M_{\rm crit}$ at $z \gg 10$, the cooling time is shorter than the dynamical timescale. In this work, we do not consider the CR acceleration in the cooled system.

The luminosity of the shock dissipation of the accretion flow to the DM halo can be estimated by 
\begin{eqnarray}
    L_{\rm{shock}}(M_{\rm halo}, z=10) &=& \frac{1}{2} \dot{M}_{\rm halo} \, V_{\rm sh}^2\frac{\Omega_{\rm b}}{\Omega_{\rm m}} \\
    \nonumber
    &=& 1.4 \times 10^{41} \, {\rm erg/s} \left(\frac{M_{\rm halo}}{10^{11} \, h^{-1} M_\odot}\right)^{1.77} , 
\label{eq:L_shock}
\end{eqnarray}
where $\dot{M}_{\rm halo}$ is the accretion rate of the halo described as \citep{2010MNRAS.406.2267F}
\begin{equation}
\begin{aligned}
\dot{M}_{\rm halo} \simeq {}&
46.1 \, M_\odot \, {\rm yr}^{-1}
\left( \frac{M_{\rm halo}}{10^{12} M_\odot} \right)^{1.1}\\
&(1 + 1.11 z)
\sqrt{\Omega_{\rm m} (1 + z)^3 + \Omega_\Lambda}.
\end{aligned}
\label{eq:M_dot_h}
\end{equation}
If some fraction of the shock luminosity is converted to photons through CRs accelerated at the accretion shock, it might be observable for some telescopes. 
The total energy of the shock dissipation for the dynamical timescale is  
\begin{eqnarray}
E_{\rm tot}(M_{\rm halo}, z=10) & \sim & L_{\rm shock} \times t_{\rm accretion}  \\
\nonumber
&=& 10^{57}\, {\rm erg} \left(\frac{M_{\rm halo}}{10^{11} \, h^{-1} M_\odot}\right)^{5/3},
\label{eq:E_tot}
\end{eqnarray}
where $t_{\rm accretion}(M_{\rm halo},z) = M_{\rm halo}/\dot{M}_{\rm halo}$ is the accretion timescale of the halo.

If ten percent of this energy is converted to the thermal energy of the surrounding gas within  $r\leq 10 R_{\rm vir}$ through CRs accelerated by the accretion shock, the gas is heated to 
\begin{eqnarray}
T(M_{\rm halo}, z=10) & = & \frac{0.1E_{\rm tot}}{\frac{4}{3}\pi (10R_{\rm vir})^3 n_{\rm IGM}k_{\rm B}} \\
\nonumber
&=& 3.3 \times 10^3 \, {\rm K} \left(\frac{M_{\rm halo}}{10^{11} \, h^{-1} M_\odot}\right)^{2/3},
\label{eq:T}
\end{eqnarray}
where $n_{\rm IGM} = \frac{\Omega_{\rm b} \rho_{\rm crit , 0}}{m_{\rm p}} (1+z)^{3}$ is the number density in the IGM medium and $k_{\rm B}$ is the Boltzmann constant. 
Since the IGM temperature at $z\sim 10$
is on the order of $10$ K, CRs accelerated by the accretion shock potentially heat the IGM.

Before investigating the achievable maximum CR energy accelerated by the accretion shocks, we first examine whether these accretion shocks are magnetized and collisionless, which are two important physical conditions for efficient particle acceleration.
If the halo magnetic field is sufficiently weak, the Weibel instability is expected to play an important role in the shock dissipataion \citep{2019PhRvD.100f1301O}. The growth timescale of the Weibel instability can be approximated as
\begin{equation}
    t_{\rm growth} \approx \frac{1}{\beta_{\rm sh}\omega_{\rm pp}},
    \label{eq:t_growth}
\end{equation}
where $\omega_{\rm pp} = \sqrt{4\pi n_{\rm p} e^2/m_{\rm p}}$ is the proton plasma frequency. 
The intergalactic magnetic field strength (IGMF) in our local universe is estimated to be $B_{z=0}\sim 10^{-17}$ to $10^{-11}$ G \citep{2010Sci...328...73N, 2013A&ARv..21...62D, 2019ApJ...878...92V, 2022MNRAS.515..256P}. If the IGMF has already been generated before the DM halo collapses and has not been amplified by some mechanisms, 
IGMF at a redshift of z is given by $B_{z=0}(1+z)^2$. 
In the DM halos, the IGMF is amplified by the factor $\Delta_c^{2/3}$ due to gas compression in the DM halo. 
Therfore, the magnetic field strength in the DM halo is estimated as $B_{{\rm halo,}z}=B_{z=0}\Delta_c^{2/3}(1+z)^2$.

\begin{figure}
    \centering
    \includegraphics[width=1.0\linewidth]{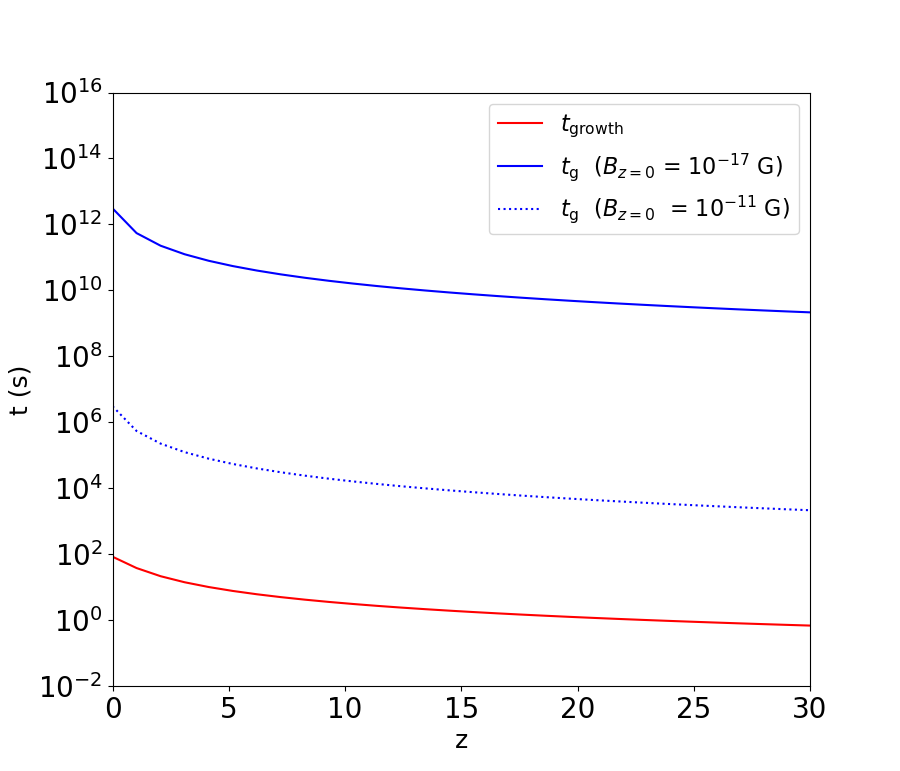}
    \caption{Comparison between the gyro-period $t_{\rm g}$ and the growth timescale of Weibel instability $t_{\rm growth}$ for halos with $M_{\rm crit}$. $t_{\rm growth}$ is always much shorter than $t_{\rm g}$, suggesting the accretion shock to be weakly magnetized.}
    \label{fig:magnetized}
\end{figure}

Fig.~\ref{fig:magnetized} compares the Weibel instability growth timescale $t_{\rm growth}$ and the gyro-period $t_{\rm g} = 2\pi m_{\rm p}c/eB_{\rm halo,z}$. We find $t_{\rm growth} \ll t_{\rm g} $, indicating that the Weibel instability can grow much faster than the proton gyro-period and that the background magnetic field is too weak to suppress its growth. This result supports the assumption that the accretion shocks are weakly magnetized, resulting in the non-relativistic Weibel-mediated shock.

Efficient particle acceleration is generally associated with shocks in which the particle gyro-radius $r_{\rm g}$ is much larger than the microscopic shock-transition thickness,  $L_{\rm sh}$, which is $10 - 100 \, c/\omega_{\rm pp}$ for the relativistic Weibel mediated shock \citep{2008ApJ...682L...5S, 2020Galax...8...33V}. Hence we compare $r_{\rm g}$ with $L_{\rm sh}$ to assess whether the background magnetic field significantly affects particle dynamics across the shock transition.

We next examine whether the accretion shocks are collisionless. A shock is collisionless when plasma processes, rather than Coulomb collisions, dominate its microscopic structure. The Coulomb mean free path $\lambda_{\rm Coulomb}$ is expressed as
\begin{equation}
    \lambda_{\rm Coulomb} \approx v_{\rm th} \tau_{\rm pp}.
    \label{eq:l_coulomb}
\end{equation}
Here $v_{\rm th} = \sqrt{2k_{\rm B}T_{\rm vir}/m_{\rm p}}$ is the thermal velocity and $\tau_{\rm Coul} = \frac{3\sqrt{m_{\rm p}}(k_{\rm B}T_{\rm vir})^{3/2}}{4\sqrt{\pi}n_{\rm p}e^4 \ln{\Lambda}}$ is the proton-proton Coulomb collision time with $\ln{\Lambda} = 10$ \citep{1962pfig.book.....S, 1965RvPP....1..205B}.

\begin{figure}
    \centering
    \includegraphics[width=1.0\linewidth]{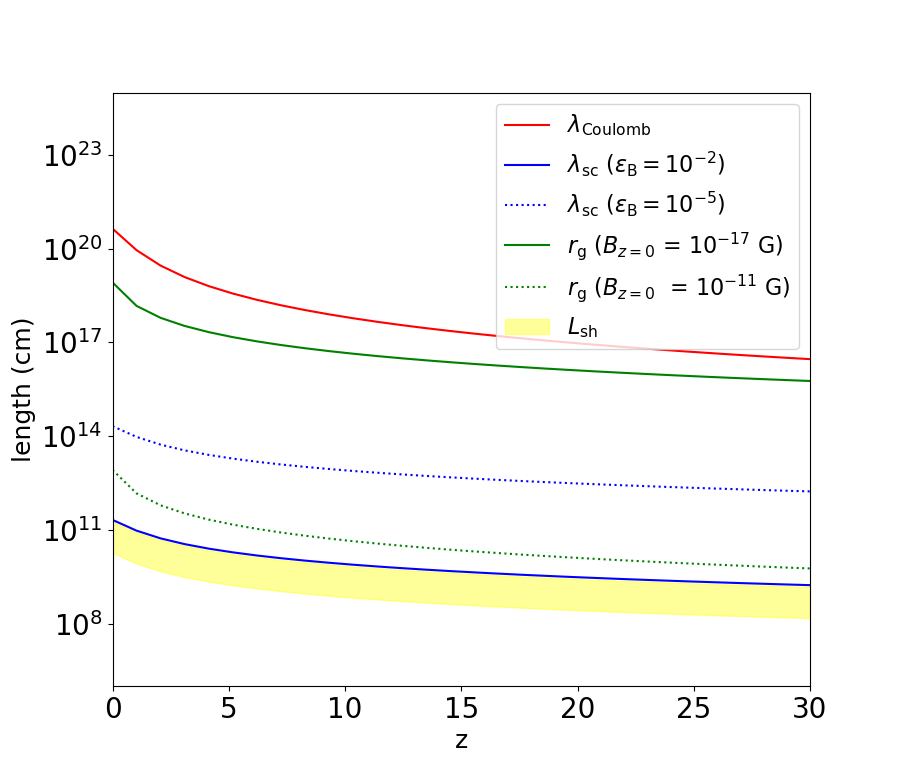}
    \caption{Comparison between various length scales the Coulomb free path $\lambda_{\rm Coulomb}$, the scattering mean free path $\lambda_{\rm sc}$ and the gyro-radius $r_{\rm g}$ for halos with $M_{\rm crit}$. The yellow shaded area represents the range of the shock depth.}
    \label{fig:collionless}
\end{figure}

The comparison between $\lambda_{\rm Coulomb}$, $L_{\rm sh}$ and $r_{\rm g} = m_{\rm p}v_{\rm th}c/eB_{\rm halo,z}$ is shown in Fig.~\ref{fig:collionless}. Based on our calculations, $\lambda_{\rm Coulomb}$ is always much larger than $\lambda_{\rm sh}$ and $r_{\rm g}$, indicating Coulomb collisions are subdominant to plasma-mediated processes on the relevant microscopic scales and hence the shock is collisionless. 
The estimated shock-transition thickness $L_{\rm sh}$ is also shown as the yellow shaded region. Since $r_{\rm g} \gg L_{\rm sh}$, the background magnetic field is unlikely to control proton dynamics across the shock transition, supporting the approximation again that the accretion shocks are weakly magnetized, Weibel-mediated collisionless shock. 
Plasma simulations have demonstrated that nonthermal particles can be accelerated in a relativistic Weibel-mediated collisionless shock \citep{2008ApJ...682L...5S,2009ApJ...695L.189M,2013ApJ...771...54S}. It is reasonable to expect that particle acceleration will work even in the nonrelativistic Weibel-mediated shock, since the electromagnetic structure around the collisionless shock remains unchanged \citep{2008ApJ...681L..93K}.

We note that $\lambda_{\rm Coulomb} \propto M_{\rm halo}^{4/3}$, $L_{\rm sh} \propto M_{\rm halo}^0$, and $r_{\rm g} \propto M_{\rm halo}^{1/3}$. These scalings imply that, under the assumptions adopted here, the conclusions above remain valid for accretion shocks associated with more massive DM halos ($M_{\rm halo}>M_{\rm crit}$). 

\section{Maximum accelerated energy}
\label{section:Emax}
In Sec.~\ref{section:shock} we showed that accretion shocks from halos with mass larger than $M_{\rm crit}$ are ideal sites to accelerate particles. Now we study the maximum particle energy accelerated by the accretion shocks. The upstream magnetic fields are assumed to be quite weak since no sufficient CRs are injected into IGM and trigger magnetic turbulence. Therefore, accretion shocks should be mediated by Weibel instability. The acceleration timescale in non-relativistic Weibel-mediated shocks is given by \citep{2019PhRvD.100f1301O}

\begin{equation}
t_{\mathrm{acc},s} = 
\frac{40\pi}{\alpha \epsilon_{\mathrm{B}} \beta_{\mathrm{sh}}^{4}}
\frac{\hat{p}^{3}}{\sqrt{\hat{p}^{2} + (m_{s} / m_{p})^{2}}}
\omega_{\mathrm{pp}}^{-1},
\label{eq:t_acc}
\end{equation}
where $\alpha \approx 10$ is a numerical factor, $\epsilon_{\rm B} =B_{\rm sh}^2/4\pi m_{\rm p}n_{\rm p}V_{\rm sh}^2, \beta_{\rm sh}=V_{\rm sh}/c, \hat{p} = p/m_{\rm p}c$ and the subscript $s=e,p$ represents particle species. $B_{\rm sh}$ is the strength of the magnetic field generated in the shock. 
For reference, we also consider the shock acceleration with the Bohm diffusion in this work. In this case, the acceleration time is given by \citep{1983RPPh...46..973D}
\begin{equation}
t_{\mathrm{acc},s} = 
\frac{20 \kappa}{v_{\rm sh}^2},
\label{eq:t_acc,b}
\end{equation}
where $\kappa = vr_{\rm g}/3$ is the Bohm diffusion coefficient. Balancing the acceleration time to the loss timescale (e.g., cooling, escaping and etc.), the maximum achievable particle energy can be estimated.

\subsection{Proton}
For the cooling effects of protons, three physical processes are considered, i.e., Coulomb scattering and hadronic interaction with ambient medium as well as inverse Compton scattering (IC) with the cosmic microwave background (CMB). Adopting the Coulomb energy losses given by \citet{1994A&A...286..983M}, the Coulomb cooling timescale can be expressed as
\begin{equation}
    t_{\rm Coulomb} \approx 3.2 \times 10^{15}\, \beta_{\rm p} n_{\rm e}^{-1} \, \frac{T_{\rm p}}{1 \, \rm GeV} \, {\rm{s}}.
    \label{eq:t_Coulomb}
\end{equation}

The hadronic interaction timescale is
\begin{equation}
t_{\rm pp} = \frac{1}{\kappa_{\rm pp} \, \sigma_{\rm pp}(E_{\rm p}) \, n_{\rm p} \,\beta_{\rm p}c} \approx 6.7 \times 10^{25} \, \left(\frac{\sigma_{\rm pp}}{30\, \rm mb} \right)^{-1} \left(\frac{n_{\rm p}}{1 \, \rm cm^{-3}} \right)^{-1} \, \rm s,
\label{eq:t_pp}
\end{equation}
where $\kappa_{\rm pp} \approx 0.5$ is the inelastic coefficient. For protons with kinetic energy $T_{\rm p} \lesssim 100$ GeV, the cross section $\sigma_{\rm pp}$ is given by \citep{2014PhRvD..90l3014K}

\begin{equation}
\begin{aligned}
\sigma_{\rm pp}(T_{\rm p})
={}&
\left[
30.7
-0.96\ln\left(\frac{T_{\rm p}}{T_{\rm th}}\right)
+0.18\ln^2\left(\frac{T_{\rm p}}{T_{\rm th}}\right)
\right]\\
&\left[
1-\left(\frac{T_{\rm th}}{T_{\rm p}}\right)^{1.9}
\right]^3 \ {\rm mb},
\end{aligned}
\end{equation}
where $T_{\rm th}=279.7\ {\rm MeV}$ is the threshold kinetic energy.

For $M_{\rm halo}>M_{\rm crit}$, the downstream emission can fully ionize the  upstream photo-ionization precursor region of the accretion shock. 
Since the gas is neutral further upstream from the precursor region, magnetic turbulence is not generated by any plasma instabilities. 
Therefore, the acceleration region is limited by the size of the photo-ionization, $R_{\rm pre}$. Then the escaping timescale is
\begin{equation}
    t_{\rm esc} = \frac{R_{\rm pre}^2}{\kappa (E_{\rm p})}
    \label{eq:t_esc}
\end{equation}
$\kappa$ is the diffusion coefficient and the photo-ionization precursor length $R_{\rm pre}$ can be estimated by \citep{2017ApJS..229...34S}
\begin{equation}
    R_{\rm pre} = \frac{\phi V_{\rm sh}}{n_{\rm p}\alpha_{\rm B}(T_{\rm pre})}.
    \label{eq:R_pre}
\end{equation}
$\phi$ is the number of upstream ionizing photons produced per hydrogen atom \citep{2011Ap&SS.335..345D},
\begin{equation}
\phi = 
\begin{cases}
0.2 \, (V_{\rm sh}/100~{\rm km~s}^{-1})^{2}, & 100 < V_{\rm sh} < 280 \ \mathrm{km\,s^{-1}} \\[6pt]
10 \, (V_{\rm sh}/400~{\rm km~s}^{-1})^{5}, & 280 < V_{\rm sh} < 400 \ \mathrm{km\,s^{-1}} \\[6pt]
10 \, (V_{\rm sh}/400~{\rm km~s}^{-1})^{2}, & V_{\rm sh} > 400 \ \mathrm{km\,s^{-1}}
\end{cases}
\label{eq:phi_up}
\end{equation}
$T_{\rm pre} \sim 10^4$ K is the temperature at the precursor \citep{2017ApJS..229...34S}. $\alpha_B(T)$ is the $H_{\rm II}$ recombination coefficient \citep{1997MNRAS.292...27H}
\begin{equation}
\alpha_{\rm B}(T_{\rm pre}) = 2.753 \times 10^{-14} \ \text{cm}^3 \text{s}^{-1}
\frac{\lambda^{1.5}}{\left[1 + \left(\dfrac{\lambda}{2.74}\right)^{0.407}\right]^{2.242}} ,
\label{eq:alpha_B}
\end{equation}
where $\lambda \equiv (T_{\rm pre}/ 315614~\text{K})^{-1}$.
Inserting $n_{\rm p} \propto (1+z)^3$ and Eq.~\ref{eq:V_c}, Eq.~\ref{eq:R_pre} can be modified as
\begin{equation}
\begin{aligned}
    R_{\rm pre} \approx {}&
    6.8 \times 10^{20}  \left(\frac{\phi}{0.8}\right) \left(\frac{M_{\rm halo}}{10^{11} \, M_{\odot}}\right)^{1/3}\\
    &\left(\frac{1+z}{10}\right)^{-5/2} \left( \frac{\alpha_{\rm B}}{2.6 \times 10^{-13} \, \rm cm^3 s^{-1}}\right)^{-1} {\rm cm} .
    \end{aligned}
\end{equation}

The cooling time of IC scattering with CMB photons can be estimated as
\begin{equation}
\begin{aligned}
t_{\mathrm{IC,p}} =
\begin{cases}
\displaystyle
\frac{3m_{\rm p}^4c^3}
{4\sigma_{\rm T}m_{\rm e}^2U_{\mathrm{CMB}}E_{\rm p}}
\\
\displaystyle
\approx 4.3\times10^{29}(1+z)^{-4}
\left(\frac{E_{\rm p}}{1\,\rm GeV}\right)^{-1}
\,\rm s,
& E_{\rm p}>1\,\rm GeV, \\[8pt]
\displaystyle
\frac{3m_{\rm p}^3c}
{8\sigma_{\rm T}m_{\rm e}^2U_{\mathrm{CMB}}}
\\
\displaystyle
\approx 4.3\times10^{29}(1+z)^{-4}
\,\rm s,
& E_{\rm p}<1\,\rm GeV.
\end{cases}
\end{aligned}
\label{eq:t_IC_p}
\end{equation}

The total cooling timescale can be calculated as
\begin{equation}
    t_{\rm cool}^{-1} = t_{\rm Coulomb}^{-1} + t_{\rm esc}^{-1} + t_{\rm pp}^{-1} + t_{\rm IC}^{-1}.
    \label{eq:t_cool}
\end{equation}

\begin{figure*}
    \centering
    \includegraphics[width=0.5\linewidth]{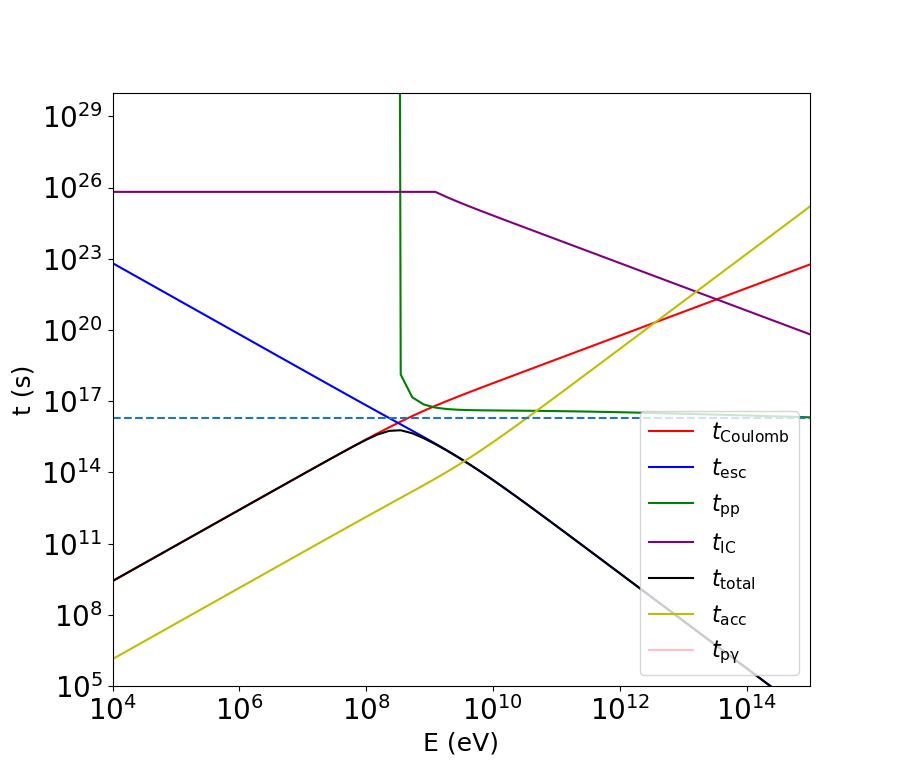}
    \includegraphics[width=0.5\linewidth]{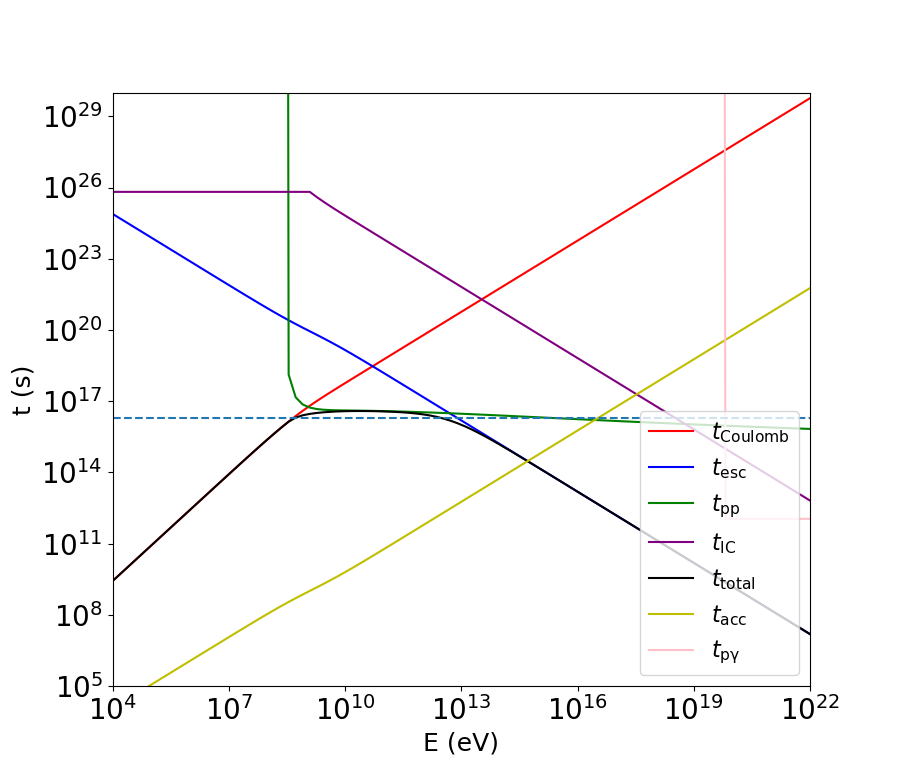}
    \caption{Different timescales for protons accelerated at accretion shocks from halos with $M_{\rm halo} = M_{\rm crit}$ at $z=8$, where $\epsilon_{\rm B} = 10^{-2}$. The blue dashed ‌horizontal‌ line labels the age of the universe $t_{\rm H}$. Upper panel: Weibel-mediated case. Lower panel: Bohm diffusion case. }
    \label{fig:time_p}
\end{figure*}

Fig.~\ref{fig:time_p} compares the relevant acceleration and cooling timescales. Balancing Eq.~\ref{eq:t_acc} and Eq.~\ref{eq:t_cool}, we estimate the maximum proton energy. 
For $M_{\rm halo}=M_{\rm crit}$ at $z=8$ and $\epsilon_{\rm B}=10^{-2}$, the maximum proton energy is limited by the escape from the photo-ionized precursor region and the maximum energy is about $10$ GeV.
Bohm diffusion is also considered in the bottom panel where the maximum energy is also limited by the escape, but the maximum energy is about $1$ PeV. 

\begin{figure*}
    \centering
    \includegraphics[width=0.6\linewidth]{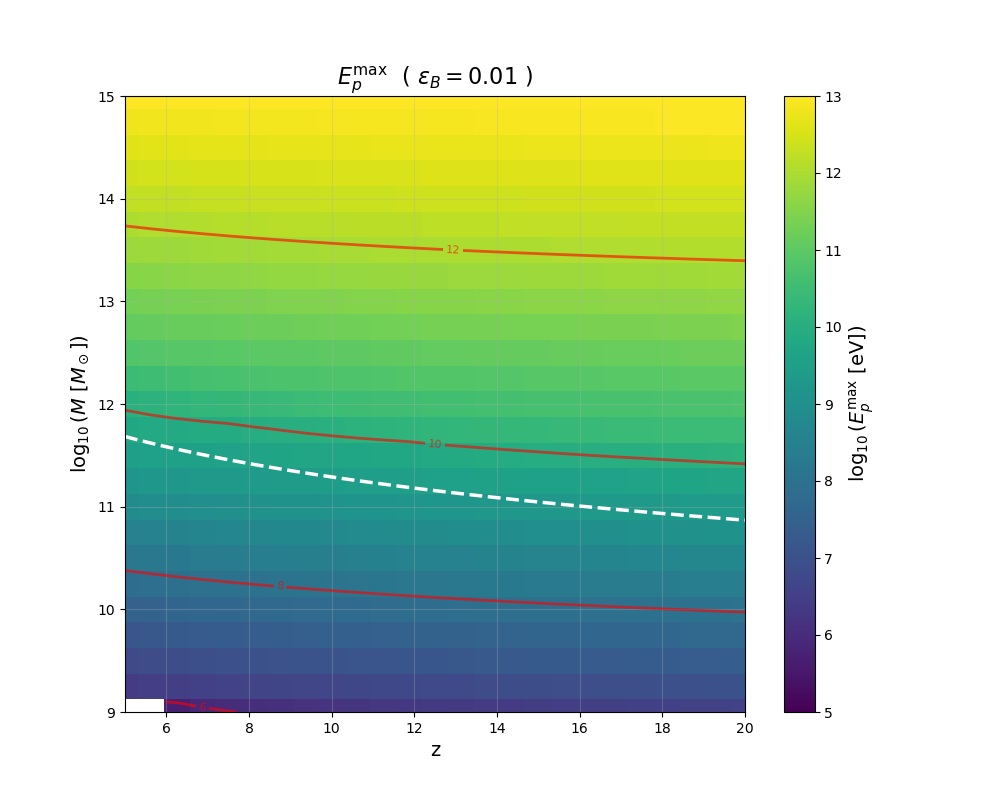}
    \includegraphics[width=0.6\linewidth]{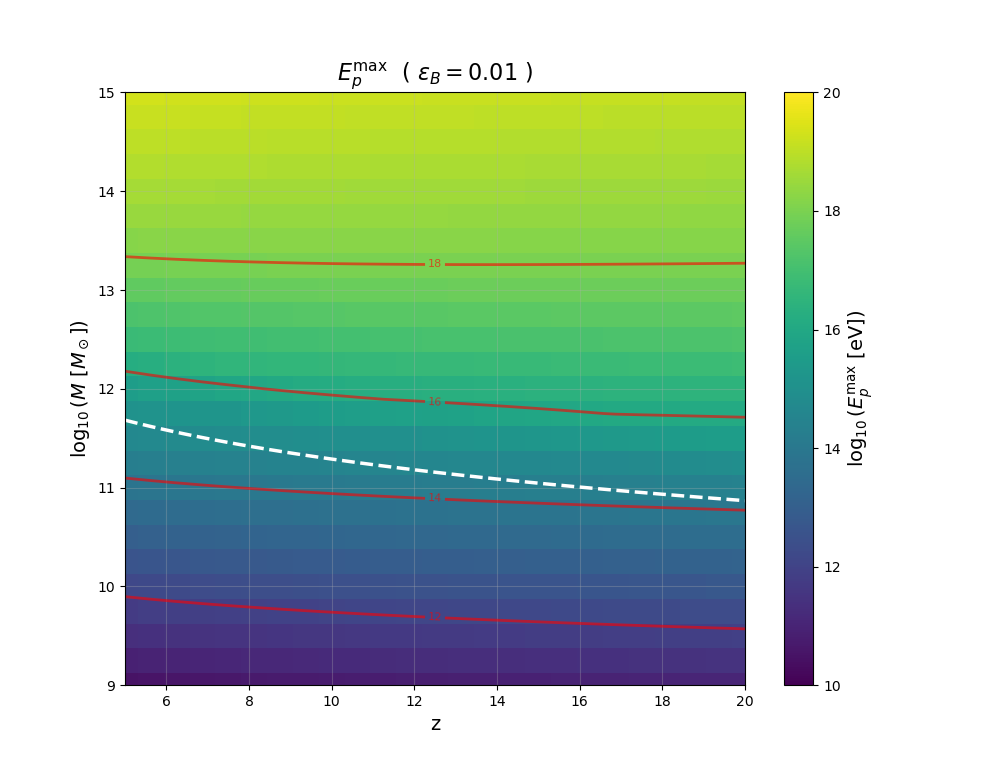}
    \caption{Maximum accelerated proton energy as a function of the halo mass $M_{\rm halo}$ and the redshift $z$. The red curves represent the contour lines with the same $\log E_{\rm p}$, and the white dashed line represents $M_{\rm crit} (z)$. $\epsilon_{\rm B}$ is fixed to be $10^{-2}$. Upper panel: Weibel-mediated case. Lower panel: Bohm diffusion case.}
    \label{fig:Ep_max}
\end{figure*}

We therefore examine whether photo-meson production involving CMB photons could limit proton acceleration. The related cooling timescale can be approximated as
\begin{equation}
    t_{\rm p\gamma}
\simeq
\frac{1}{\kappa_{\rm p\gamma}\sigma_{\rm p\gamma}c n_{\rm CMB}} \approx 8.1 \times 10^{14} \left(1+z \right)^{-3} \, \rm s,
\end{equation}
where $\kappa_{\rm p\gamma} \sim 0.2$ is the inelastic coefficient, $\sigma_{\rm p\gamma} \sim 5 \times 10^{-28} \, \rm cm^{2}$ is the cross section near $\Delta$-resonance, and $n_{\rm CMB}$ is the number density of CMB photons. The threshold proton energy is $E_{\rm p\gamma, \rm th} \approx 0.3 \, {\rm GeV}^2 / \epsilon_{\rm CMB}$ and $\epsilon_{\rm CMB}$ is the energy of CMB photons. As shown in the lower panel in Fig.~\ref{fig:time_p}, both inverse Compton scattering and photo-meson production with CMB photons have negligible effects on the maximum proton energy over the parameter range considered. 
The halo mass and the redshift dependencies of the proton maximum energies are shown in Fig.~\ref{fig:Ep_max}.
The white dashed line shows the function of $M_{\rm crit}(z)$. Only halos with mass larger than $M_{\rm crit}(z)$ can fully ionize the pre-shock medium and accelerate particles effectively. Hence, this dashed curve represents a lower boundary for the parameter space allowed in this work. As shown in Fig.~\ref{fig:Ep_max}, the proton maximum energy increases with the mass of DM halos and redshift because of a larger shock velocity.

\subsection{Electron}
For relativistic electrons, they lose energy mainly through synchrotron radiation and inverse Compton scattering. The cooling timescale can be given by \citep{2020ApJ...895...53H}
\begin{equation}
    \tau_{\rm cool,e} = 2.5 \left(\frac{E}{300 \, {\rm GeV}}\right)^{-1}\left( \frac{U_{\rm B} + U_{\rm ph}}{1 \, {\rm eV~cm^{-3}}} \right)^{-1} \, {\rm Myr},
\end{equation}
where $U_{\rm B} = \frac{1}{2}\epsilon_{\rm B}n_{\rm p}m_{\rm p}V_{\rm sh}^2$ and $U_{\rm ph}$ are energy densities of the magnetic field and the external photon background, respectively. Here we adopt $U_{\rm ph} = U_{\rm CMB} = 0.26 (1+z)^4 \, \rm eV~cm^{-3}$.

The Coulomb cooling timescale can be approximated as \citep{2015MNRAS.453.1990Y}
\begin{equation}
\begin{aligned}
    t_{\rm Coulomb,e} = {}& \frac{2\gamma_{\rm e} \beta_{\rm e}}{3\sigma_{\rm T}cn_{\rm e}\ln \Lambda}\\
    &\approx 1.7 \times 10^{15} \left( \frac{E}{1 \, \rm GeV} \right)\left( \frac{n_{\rm e}}{1 \, \rm cm^{-3}} \right)^{-1} \rm s,
    \end{aligned}
\end{equation}
where we adopt the free electron downstream density $n_{\rm e} \approx n_{\rm p}$ and $\ln \Lambda = 40$ \citep{2015MNRAS.453.1990Y}. 

\begin{figure*}
    \centering
    \includegraphics[width=0.5\linewidth]{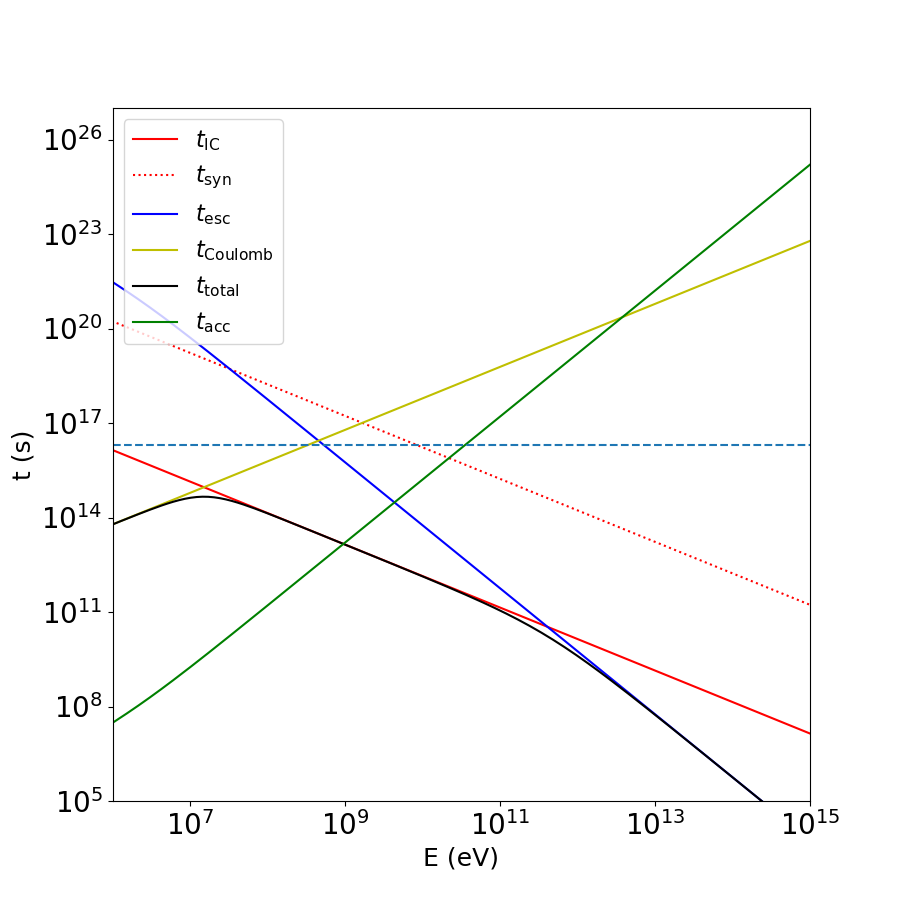}
    \includegraphics[width=0.5\linewidth]{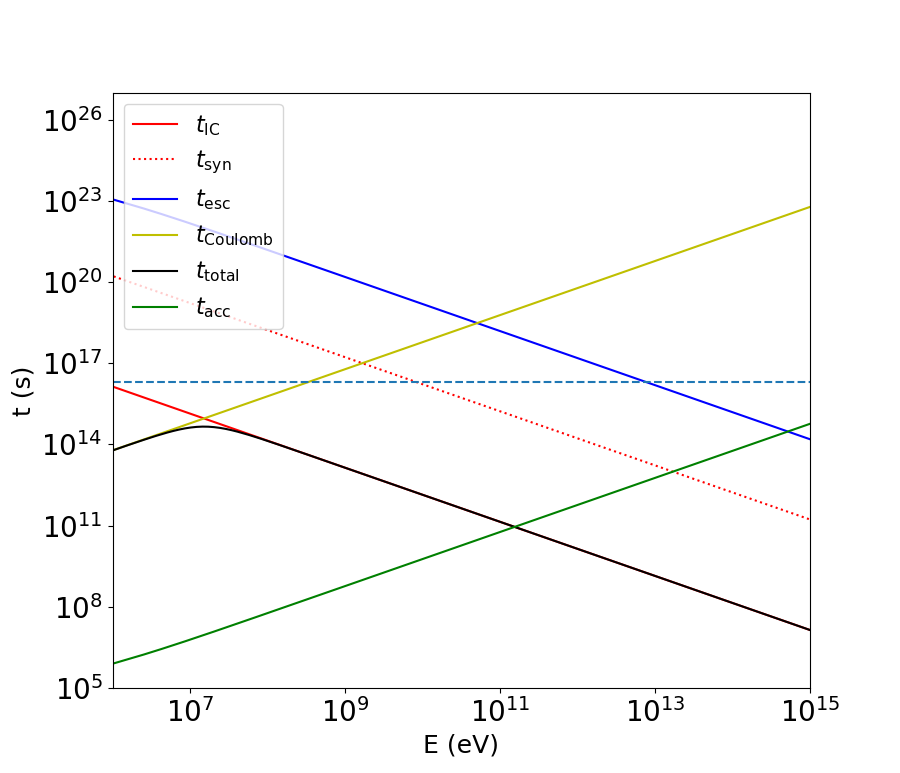}
    \caption{Same parameters as in Fig.~\ref{fig:time_p}, but various timescales for accelerated electrons. Upper panel: Weibel-mediated case. Lower panel: Bohm diffusion case.}
    \label{fig:time_e}
\end{figure*}

\begin{figure*}
    \centering
    \includegraphics[width=0.6\linewidth]{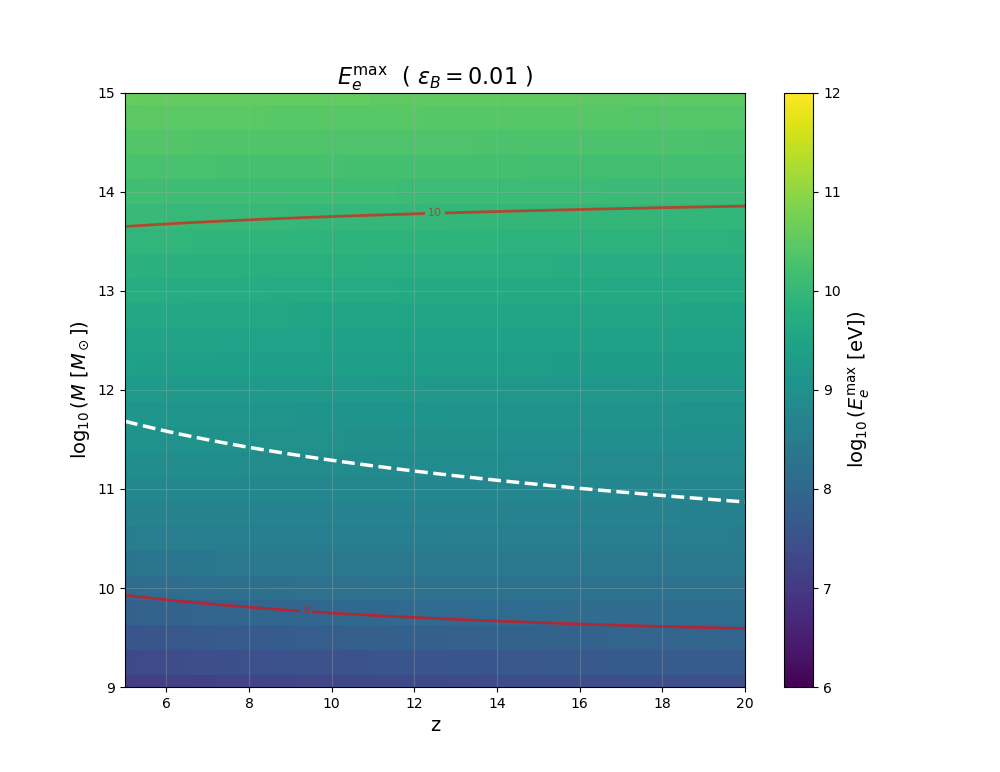}
    \includegraphics[width=0.6\linewidth]{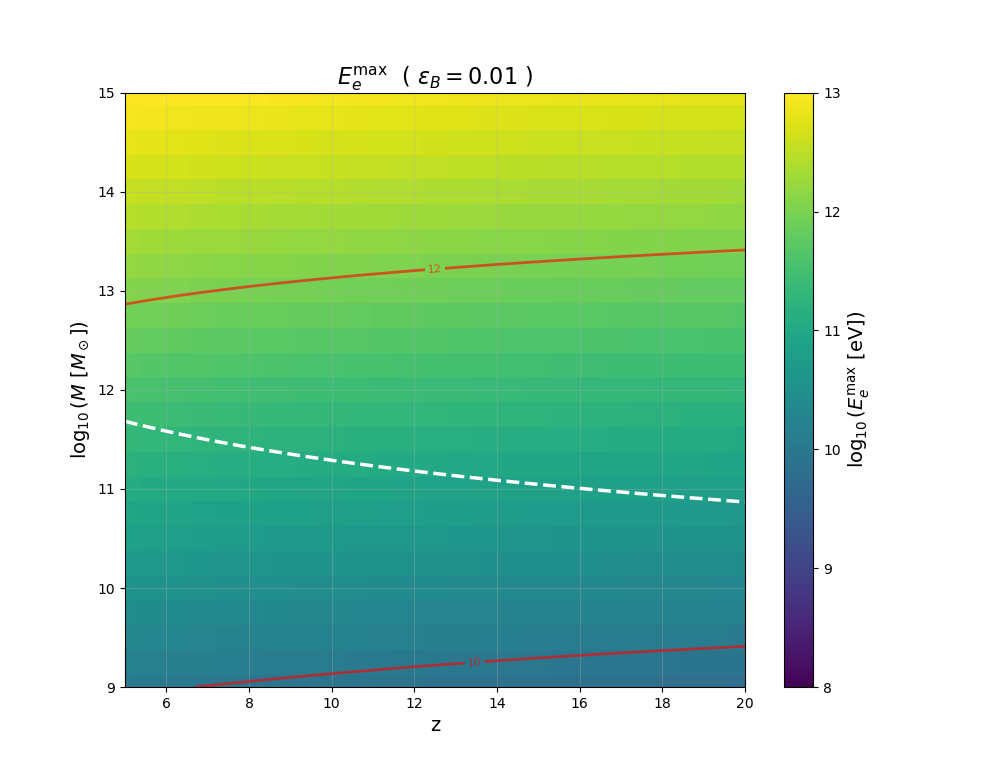}
    \caption{Same parameters as in Fig.~\ref{fig:Ep_max} , but maximum electron energy as a function of $M_{\rm halo}$ and $z$. Upper panel: Weibel-mediated case. Lower panel: Bohm diffusion case.}
    \label{fig:Ee_max}
\end{figure*}

Fig.~\ref{fig:time_e} shows the comparison between different timescales of electrons for $M_{\rm halo}=M_{\rm crit}$ at $z=8$ and $\epsilon_{\rm B}=10^{-2}$. Similar as our discussions on protons, the Bohm diffusion case is also considered in the bottom panel. The red solid line represents the total cooling timescale by $U_{\rm B } + U_{\rm CMB}$, while the red dashed line represents that by $U_{\rm B }$. The electron cooling is dominated by the inverse Compton scattering with the photon background and it limits the electron maximum energy. The halo mass and the redshift dependencies of the electron maximum energies are shown in Fig.~\ref{fig:Ee_max}. $E_{\rm e}^{\rm max}\sim 1$ GeV and $100$ GeV for the Weibel-mediated case and Bohm diffusion case, respectively. The horizontal dashed line represents the age of the universe. Similar to protons, the maximum electron energy also increases with the mass of halos owing to the higher shock velocity. For massive halos ($M_{\rm halo} > 10^{12} M_{\odot}$) the maximum electron energy decreases with redshift because of the increasing CMB photon energy density. While for halos with mass $M_{\rm halo} \lesssim 10^{10} M_{\odot}$, the escaping timescale becomes comparable to the IC cooling timescale at low redshift, modifying the redshift evolution of the maximum energy.

\section{Emissions from accelerated electrons}
\label{section:IC}
In this section, we study the emissions produced by accelerated electrons in a single halo. The energy injection rate of CR electrons associated with the accretion shock can be estimated by $L_{\rm CR,e}=\eta_{\rm CR,e} L_{\rm shock}$, where $\eta_{\rm CR,e}$ is the acceleration efficiency of CR electrons and assumed to $10^{-2}$ in this work.

The initial electron injection spectrum is hence expressed as
\begin{equation}
    \eta_{\rm CR,e} L_{\rm shock} = \int_{E_{\rm e}^{\rm min}}^{E_{\rm e}^{\rm max}} E_{\rm e} Q_{\rm e}(E_{\rm e})dE_{\rm e},
    \label{eq:injection_e}
\end{equation}
where $Q_{\rm e}(E_{\rm e}) = \frac{dN_{\rm e}}{dE_{\rm e} dt} \propto E_{\rm e}^{-s} \exp(-E_{\rm e}/E_{\rm e}^{\rm max})$ is the electron injection rate. 

The resulting accumulated electron energy spectrum is approximated by
\begin{equation}
    \frac{dN_{\rm e}(E_{\rm e})}{dE_{\rm e}} = Q_{\rm e}(E_{\rm e}) \cdot \min[t_{\rm accretion}(z), t_{\rm total}(E_{\rm e})].
    \label{eq:spectrum_e}
\end{equation}
Here $t_{\rm total}^{-1}= \tau_{\rm cool,e}^{-1} \, + 
\,t_{\rm Coulomb, e}^{-1} +\, t_{\rm esc,e}^{-1}$ is the total effective electron loss timescale. 
As shown in Fig.~\ref{fig:time_e}, the synchrotron cooling is subdominant compared to the IC cooling since the magnetic field energy density $U_{\rm B}$ is much smaller than that of CMB photons $U_{\rm CMB}$, i.e., $U_{\rm B}/U_{\rm CMB} \lesssim 0.02$ for $M_{\rm halo} < 10^{15} M_{\odot}$. Therefore, we focus on the IC emission from accelerated electrons interacting with CMB photons,
\begin{equation}
\frac{d\dot{N}_{\gamma}}{dE_{\gamma}}
=
c
\int dE_e\,
\frac{dN_e}{dE_e}
\,
\int
d\epsilon \,
n_{\rm CMB}(\epsilon)
\frac{d\sigma}{d\epsilon},
\label{eq:IC}
\end{equation}
where $\epsilon$ is the CMB photon energy before IC scattering, and $n_{\rm CMB}(\epsilon)$ is the CMB number density with $T_{\rm CMB} = 2.725 (1+z) {\,\rm K}$,
\begin{equation}
n_{\rm CMB}(\epsilon,z)
=
\frac{8\pi\epsilon^2}
{h^3c^3}
\frac{1}
{\exp\left[
\epsilon/(k_{\rm B}T_{\rm CMB})
\right]-1}
\end{equation}
Fig.~\ref{fig:Ee_max} shows that the maximum accelerated electron energy from massive halos is approximately $E_{\rm e}^{\rm max}\sim 10^{10}$ eV in the Weibel case, and can increase to $E_{\rm e}^{\rm max}\gtrsim 10^{12}$ eV in the Bohm diffusion limit.

To assess the importance of Klein-Nishina (KN) effects, we introduce the dimensionless parameter 
\begin{equation}
b \equiv \frac{4\gamma_e\epsilon_{\rm CMB}}{m_e c^2},
\end{equation}
where $\epsilon_{\rm CMB}$ is the characteristic CMB photon energy. For $z \lesssim 20$, we find $b \lesssim 10^{-3}$ for the fiducial maximum electron energy, indicating that the Thomson approximation is valid. Even in the Bohm diffusion case, $b \sim 0.1$ for the maximum electron accelerated by halos with $M_{\rm halo} = 10^{13} M_{\odot}$. Adopting the delta approximation in the Thomson limit $E_{\gamma} = \frac{4}{3}\gamma_e^2\epsilon$, we have
\begin{equation}
\frac{d\dot{N}_{\gamma}}{dE_{\gamma}}
=
c\sigma_{\rm T}
\int dE_e\,
\frac{dN_e}{dE_e}
\,
\frac{3}{4\gamma_e^2}
\,
n_{\rm CMB}
\left(
\frac{3E_{\gamma}}{4\gamma_e^2}
\right).
\end{equation}
Considering the impact of redshift on the observed photons,
the SED that we observe is
\begin{equation}
E_{\gamma,\mathrm{obs}}^2
\frac{d\Phi_\gamma}
{dE_{\gamma,\mathrm{obs}}}
=
\frac{E_{\gamma}^2}
{4\pi D_L^2}
\frac{d\dot{N}_\gamma}
{dE_{\gamma}}\bigg|_{E_{\gamma}=(1+z)E_{\gamma,\mathrm{obs}}}.
\end{equation}
Here $D_L$ is the luminosity distance at the redshift $z$.

\begin{figure*}
    \centering
    \includegraphics[width=0.6\linewidth]{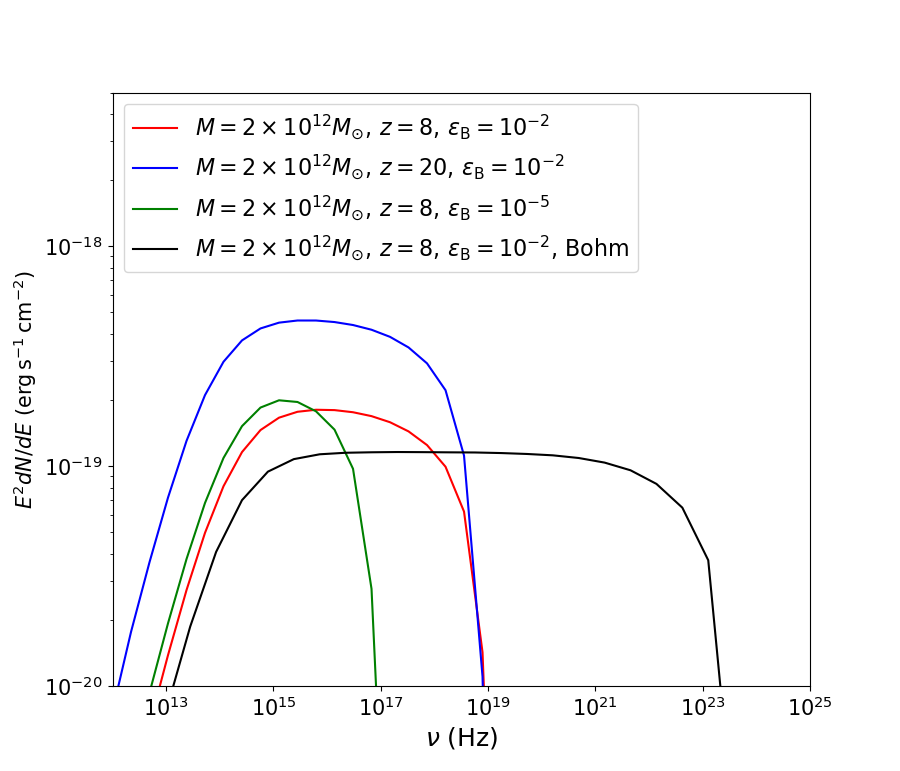}
    \includegraphics[width=0.6\linewidth]{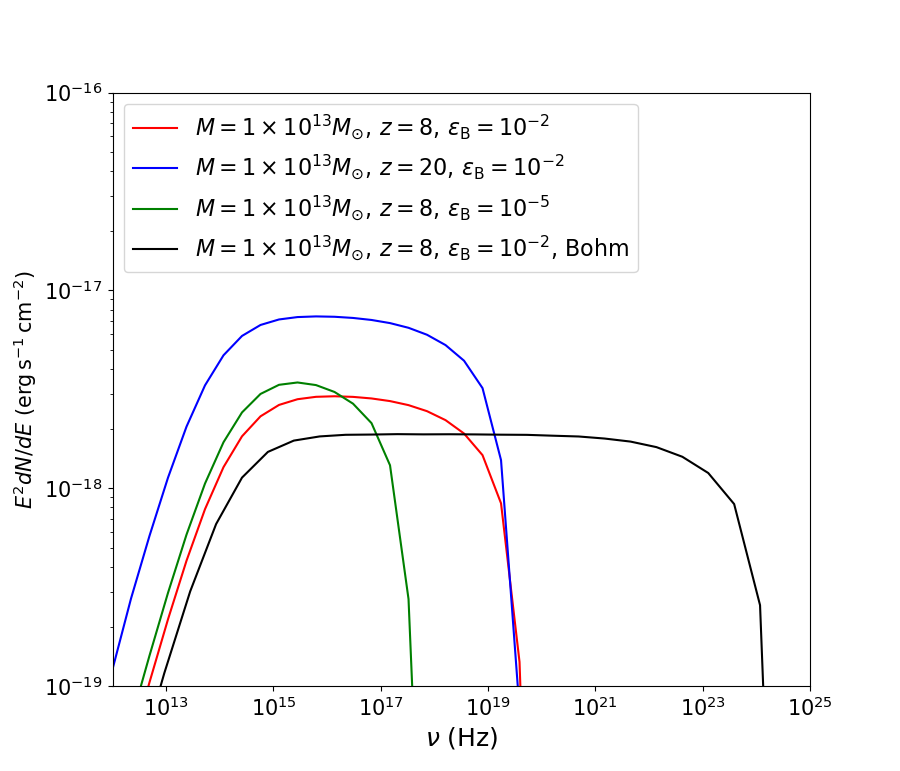}
    \caption{IC spectra produced by the scattering between CR electrons and CMB photons. The initial injected electron index is adopted as $s = 2$. Upper panel: $M_{\rm halo} = 2\ \times 10^{12} M_{\odot}$. Lower panel: $M_{\rm halo} = 10^{13} M_{\odot}$. 
    }
    \label{fig:IC}
\end{figure*}

The observed SEDs are shown in Fig.~\ref{fig:IC}, without accounting for absorption during photon propagation. The diffusion mechanisms (Bohm or Weibel) as well as the strength of the downstream magnetic turbulence (parameterized by $\epsilon_{\rm B}$) could determine the maximum accelerated electron energy, and hence affect the cutoff energies on the IC spectra. Detected emissions from massive halos at the early universe can therefore provide valuable insights into the microscopic environment at accretion shocks. 

Previous studies proposed that observed X-ray photons above $\sim 1.6$ keV could propagate across a Hubble volume with a low probability of absorption \citep{2012MNRAS.426.1349M, 2014MNRAS.445.2034K, 2022LRCA....8....3G}. Meanwhile, the optical depth within the Milky Way can be estimated by
\begin{equation}
    \tau_{\rm MW} (E) = N_{\rm H, \, MW} \sigma_{\rm ph}(E),
\end{equation}
where $N_{\rm H, \, MW} \sim 10^{20} - 10^{21} \, \rm cm^{-2}$ is the Galactic hydrogen column density and $\sigma_{\rm ph}(E) \sim 10^{-22} \left(\frac{E}{1 \, \rm keV}\right)^{-3} \, \rm cm^{2}$ is an approximate photoelectric absorption cross section \citep{1983ApJ...270..119M, 1990ARA&A..28..657M}. For X-ray photons with energies above 1 keV, the Galactic optical depth is generally $\tau_{\rm MW} \lesssim 0.1$. Thus, photons with observed energies above $\sim 1.6$ keV are expected to be less affected by absorption along their propagation and may be detectable by X-ray instruments.

The planned Lynx X-ray observatory is expected to reach a detection sensitivity of $\sim 10^{-19} \rm erg \, s^{-1} \, cm^{-2}$ in the energy band 0.5 - 2 keV \citep{2018arXiv180909642T, 2022MNRAS.509.3015H}. If this sensitivity is achieved, Lynx could potentially detect IC emission from halos with $M_{\rm halo} \gtrsim 10^{12} M_{\odot}$ at high redshifts. Furthermore, the cutoff energy of the IC spectrum may provide a means of constraining microscopic properties of high-redshift accretion shocks. 

The number of dark matter halos with $M_{\rm halo} \sim 2 \times 10^{12} \, M_{\odot}$ in the whole sky can be estimated as $N_{\rm halo} \approx \frac{dN}{d\ln M} \frac{dV}{dz}\Delta z$, where $\frac{dN}{d\ln M}$ is the number density per logarithmic mass interval in the unit of $\rm Mpc^3$ taken from \citet{2024OJAp....7E.105O}, and $\frac{dV}{dz}$ is the the comoving volume element. Adopting $\Delta z =1$, we estimate around 1600 such halos at $z=8$ and about 2 at $z=10$, suggesting that detecting emissions from these halos are possible may be feasible. However, the predicted abundance of massive halos at high redshifts remains highly uncertain. More accurate theoretical predictions and future observational constraints will be needed to assess the detectability of emission from these halos, especially at higher redshifts.

We assumed that 1$\%$ of the shock accretion power is converted into accelerated electrons ($\eta_{\rm CR,e}=10^{-2}$). If this fraction increases to 10$\%$, X-ray emissions from less massive halos could also become detectable, thereby increasing the potential detection rate.

Now we investigate whether synchrotron emissions from these massive halos can be detected. For a halo with $M_{\rm halo} = 2 \times 10^{12} M_{\odot}$ at $z = 8$, the ratio of magnetic field to CMB energy density is $U_{\rm B}/U_{\rm CMB} \approx 3 \times 10^{-4}$ for $\epsilon_{\rm B}=10^{-2}$, implying a synchrotron flux of $\sim 10^{-23} \, \rm erg \, s^{-1} \, cm^{-2}$. The observed characteristic synchrotron frequency emitted by electrons at the maximum energy can be estimated as
\begin{equation}
    \nu_{\rm max} = \frac{3eB_{\rm sh}}{4\pi m_{\rm e}c(1+z)}\gamma_{\rm e,max}^2,
    \label{eq:nu_max}
\end{equation}
where $B_{\rm sh} = \sqrt{4\pi n_{\rm p}m_{\rm p}\epsilon_{\rm B}}$ is the strength of the magnetic field generated at the shock. For the parameters adopted above, we have $\nu_{\rm max} \approx 30$ MHz and $S_{\nu = \nu_{\rm max}} \approx 10^{-7}$ Jy. These values are below the relevant sensitivity limits and/or outside the effective observing bands of current radio facilities, including LOFAR \citep{2006astro.ph.10596R,2009IEEEP..97.1431D}, LWA \citep{2014era..conf10203H} and MWA \citep{2009IEEEP..97.1497L}. For more massive halos with $M = 10^{13} M_{\odot}$ at the same redshift, we obtain $\nu_{\rm max} \approx 200$ MHz, $S_{\nu = \nu_{\rm max}} \approx 10^{-6}$ Jy, potentially reach the sensitivity limit of SKA1-Low \citep{Braun2024SKA}. However, the predicted number of such halos is much lower than the unity ($\sim 0.01$ at $z=8$), making their detection unlikely.

\section{Influence on IGM ionizaiton}
\label{section:IGM}
CR protons are widely accepted as a major agent of IGM heating \citep{2015MNRAS.454.3464S, 2017MNRAS.469..416L, 2023MNRAS.523.3671Y}. To escape from the shock and penetrate into IGM, particles should propagate beyond the photo-ionization precursor length $R_{\rm pre}$ (Eq.~\ref{eq:R_pre}) before being advected back by the upstream flow. Hence the advection timescale $t_{\rm ad} = \kappa/V_{\rm sh}^2$ should be larger than the escaping timescale $t_{\rm esc}$ in Eq.~\ref{eq:t_esc}. In the other word, $t_{\rm ad} < t_{\rm esc}$ means that CRs are advected to the downstream region quickly before they propagate $R_{\rm pre}$. Only particles around $E_{\rm max}$ can satisfy this condition, escape from the acceleration sites, and may heat the IGM medium.

The total CR cooling time in IGM can be described as $t_{\rm c, \, IGM}^{-1} = t_{\rm Coulomb, \, IGM}^{-1} + t_{\rm pp,\, IGM}^{-1} + t_{\rm ion,\, IGM}^{-1}$, where the Coulomb and hadronic cooling timescale in IGM are related to the IGM number density. To calculate the Coulomb timescale in IGM, we assume the number density of free electron is $10^{-4} n_{\rm IGM}$. The ionization cooling timescale $t_{\rm ion,\, IGM}$ is also considered since IGM at the early universe is almost neutral, and the ionization process could become important. The ionization energy loss rate is given by \citep{1994A&A...286..983M} 
\begin{equation}
\begin{aligned}
-\left(\frac{dE}{dt}\right)_{\mathrm{ion},Z=1} = {}&
1.82 \times 10^{-7} \left( \frac{n_{\mathrm{IGM}}}{1 \, \mathrm{cm}^{-3}} \right)\\
&\left( 1 + 0.0185 \ln\beta \, H[\beta - \beta_0] \right)
\frac{2\beta^2}{\beta_0^3 + 2\beta^3} \ \frac{\mathrm{eV}}{\mathrm{s}},
\end{aligned}
\label{eq:ionization_loss_proton}
\end{equation}
where $\beta_{0} = 0.01$ and $H$ represents the Heaviside step function. For relativistic protons whose $\beta \sim 1$, $t_{\rm ion,\, IGM}$ can be expressed as
\begin{equation}
    t_{\rm ion,\, IGM} = \frac{E_{\rm p}}{(dE/dt)_{\rm ion}} \approx 10^{22} \left(\frac{E_{\rm p}}{1 \, \rm GeV} \right)\left(1+z \right)^{-3} \, \rm s
\end{equation}

\begin{figure}
    \centering
    \includegraphics[width=1.0\linewidth]{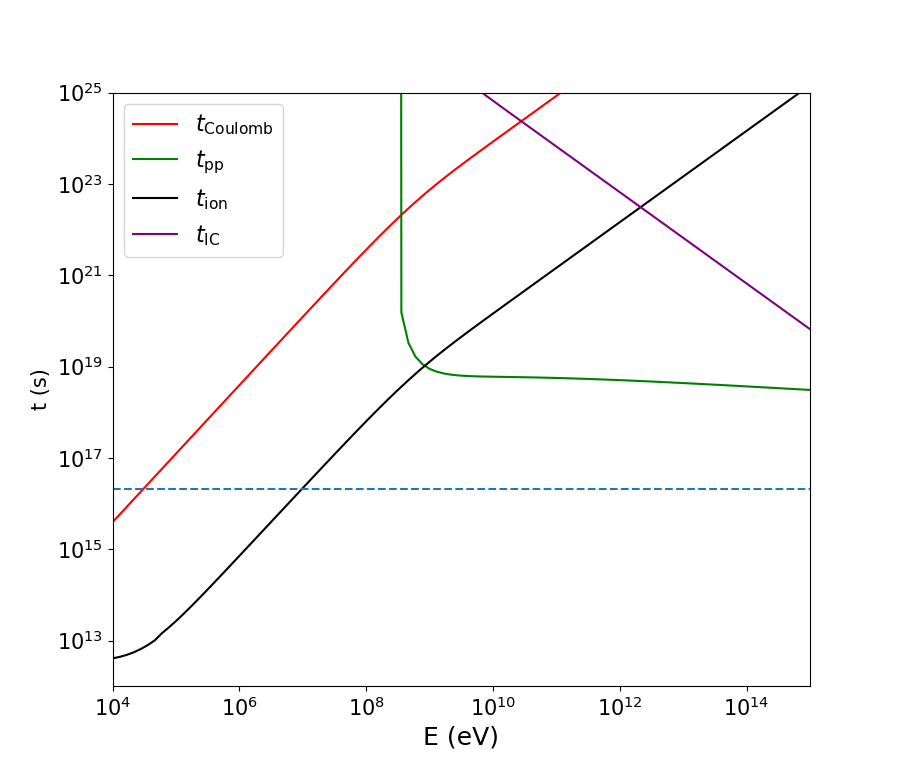}
    \caption{CR proton cooling timescales in IGM. At low energy $E < 10^{9}$ eV, protons lose energy mainly through ionization loss. For high-energy particles, the hadronic interaction with IGM becomes dominant.}
    \label{fig:tp_IGM}
\end{figure}

Fig.~\ref{fig:tp_IGM} illustrates the CR cooling timescales in IGM. For protons with $E_{\rm p} > 1$ GeV, their energy losses are dominated by hadronic interaction. For protons with even higher energy the cooling through IC scattering with CMB would also become important. These parts of energy losses can hardly transfer into the thermal energy of IGM medium. Moreover, the cooling timescales of these particles are much longer than the age of the universe $t_{\rm H}$ (blue dashed line), indicating that the escaping CRs can hardly heat up IGM efficiently through CR ionization and hadronic interaction. However, other CR heating processes could heat the IGM in the early universe. The escaping CRs could excite plasma waves through some plasma instabilities \citep{1966PhFl....9.2377K, 1984JGR....89.2673W}. The energy of the plasma waves is eventually converted to IGM due to dissipation \citep[e.g.][]{2026arXiv261004586O}. The electric current of the escaping CRs induces the resistive electric field, which heats IGM through the resistive heating \citep{2023MNRAS.523.3671Y}. In addition, the resistive electric field can induce the discharge process \citep{2022ApJ...929..106O, 2024ApJ...970..171O}, which also heat IGM. We do not understand how much these processes through collective plasma physics can heat IGM, which should be addressed to evaluate the CR heating in the early universe.

\begin{figure}
    \centering
    \includegraphics[width=1.0\linewidth]{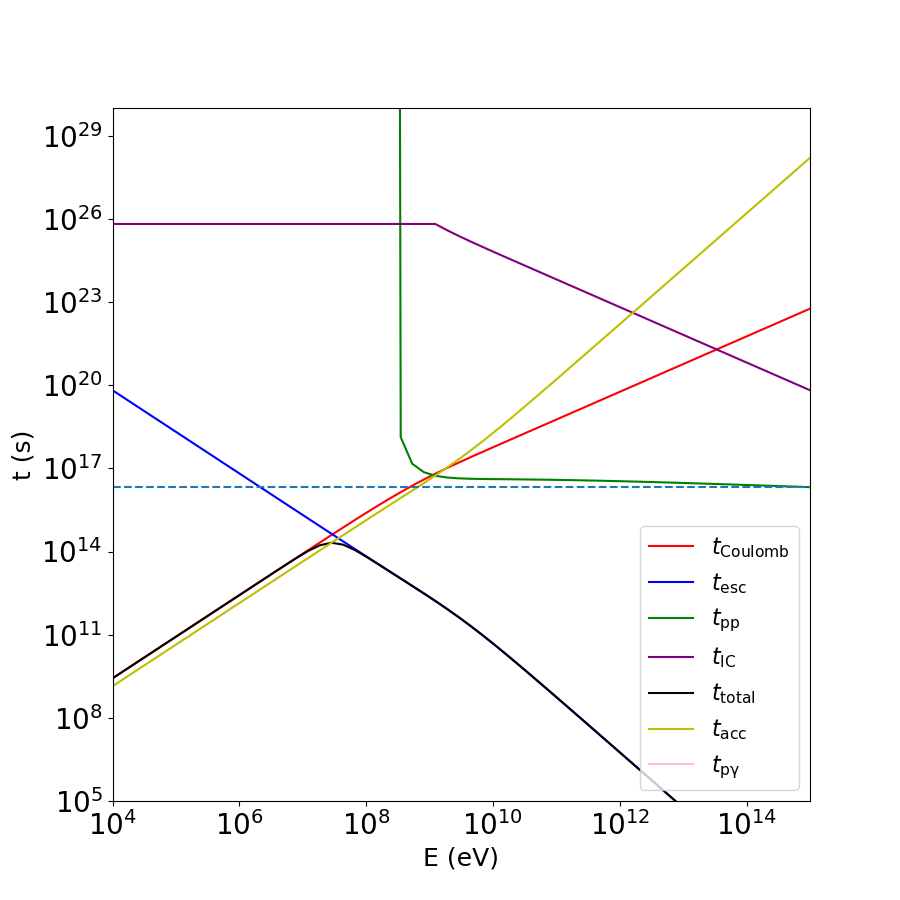}
    \caption{Same as Fig.~\ref{fig:time_p} but a much smaller $\epsilon_{\rm B}$ is assumed ($\epsilon_{\rm B}=10^{-5}$). In this case the acceleration timescale is already comparable to the Coulomb timescale at low energies. For even smaller $\epsilon_{\rm B}$, no particle acceleration could happen.}
    \label{fig:1e-5}
\end{figure}

To generate escaping CRs with lower energies, a small $\epsilon_{\rm B}$ is expected, in which case the CR acceleration time extends while their escaping time shrinks, resulting in a smaller maximum energy. Various related timescales at the accretion shock are calculated in Fig.~\ref{fig:1e-5}. Though the maximum proton energy decreases to around 10 MeV, their Coulomb cooling timescale also becomes comparable to the escaping timescale, proposing these particles would lose most of their energy before being injected into IGM. For even smaller $\epsilon_{\rm B}$, the acceleration timescale would be longer than the cooling timescale, hence no particles can be accelerated.

Besides CR protons, UV and X-ray photons emitted by CR electrons could escape into IGM and heat the ambient medium as well. The mean free path of these photons in a neutral IGM at high redshift can be estimated as \citep{2017ApJ...840...39M}

\begin{equation}
    \lambda_{\rm X} = 43.7 \, {\rm Mpc} \, \left(\frac{E}{1 \, \rm keV}\right)^{3.2}\left(\frac{1+z}{10}\right)^{-3}
\end{equation}

For a rough prediction, we assume all of the electron energy could transfer into $\sim$ 0.7 keV X-ray photons. At $z \sim 10$, $\lambda_{\rm X} \approx 8.5$ Mpc, smaller than the average distance between massive halos. Therefore these X-ray emissions can only heat up medium surrounding halos on average by the amount

\begin{equation}
    \Delta T_{\rm IGM} = \frac{f_{\rm heat}E_{\rm X}}{k_{\rm B} N_{\rm IGM}},
    \label{eq:dT}
\end{equation}
where $f_{\rm heat} \lesssim 0.1$ is the fraction of X-ray photons deposited as heat in the weakly-ionized medium \citep{2010MNRAS.404.1869F}, $E_{\rm X}$ is the total X-ray energy emitted by the electrons and $N_{\rm IGM} = \frac{4}{3}\pi n_{\rm IGM}\lambda_{\rm X}^3$ is the total number of hydrogen within $\lambda_{\rm X}$. The total released energy in the X-ray band is $E_{\rm X} = \eta_{\rm CR,e} L_{\rm sh} t_{\rm accretion} \approx 10^{-2}\times (1/2) M_{\rm halo}V_{\rm sh}^2 \frac{\Omega_{\rm b}}{\Omega_{\rm m}}$. Inserting into Eq.~\ref{eq:dT}, $\Delta T_{\rm IGM} \sim 1$ K for halos with $M_{\rm halo} = 2 \times 10^{12} M_{\odot}$. If $10\%$ of the shock accretion power is converted into accelerated electrons, $\Delta T_{\rm IGM} \sim 10$ K, 
This is an optimistic estimation on $\Delta T$ since not all of the electrons can emit photons that can heat IGM efficiently. Although the exact temperature change of IGM should be even smaller, it could be observed in a future 21 cm line observation \citep{2023MNRAS.519.4869B, 2023MNRAS.526.4262G, 2026arXiv261115858P}.

\section{Conclusions}
\label{section:conclusion}
In this work we study the CRs produced by accretion shocks from massive DM halos at high redshifts ($z\sim 10$). The maximum achievable energies of electrons and protons are both considered. The energy fraction that transfers into the downstream magnetic field $\epsilon_{\rm B}$ is set to $10^{-2}$ as a benchmark. The maximum electron and proton energies accelerated by halos with $M_{\rm crit}$ can reach around $10^{9}$ eV and $10^{10}$ eV, respectively. Adopting the Bohm diffusion limit, these energies would boost to much higher energies. 

Electrons accelerated by dark matter halos with mass $M_{\rm halo} \gtrsim 10^{12} M_{\odot}$ at $z \sim 10$ could produce X-ray emissions detectable in our current universe. These electrons lose their energy mainly through inverse Compton scattering with CMB photons, while the synchrotron cooling can be negligible. However, the microscopic environment downstream determines the maximum accelerated energy. Studying the radiation from massive halos, especially the features on the X-ray spectra, can help us to better understand the physical properties of the turbulence triggered by the accretion shock and the mechanisms of particle acceleration at the early universe. The predicted number of these halos is larger than the unity, proposing the possibility to detect signals from these objects. However, observable radio emissions can only be produced by more massive halos whose estimated number is much smaller than the unity, which is not promising to be observed.

Because the shock velocity of the accretion shock is almost stationary, only protons with energy close to the maximum energy can escape from the acceleration site and propagate into the IGM. The cooling timescales of these high-energy particles with $E_{\rm p} \gg 10$ MeV are much longer than the age of the universe. Their cooling effects are dominant by hadronic interaction and IC collisions with CMB photons. Consequently, although the highest-energy protons can escape into the IGM, they can hardly deposit their energies into the IGM. 

Reducing $\epsilon_{\rm B}$ could provide an alternative solution to lower the maximum CR energy. However, efficient proton acceleration requires the proton cooling timescale to exceed the acceleration timescale, which imposes a lower limit of $\epsilon_{\rm B} \sim 10^{-5}$. In this case, the maximum energy is about $10$ MeV, at which CRs can contribute significantly to IGM ionization in principle. However, their escaping timescale from the shock is comparable to the cooling timescale, indicating that these particles would lose most of their energy before escaping into IGM. As a result, the IGM medium at the early universe is hardly heated by ionization and Coulomb scattering of CRs originating from massive halos. 
Whether other heating processes (resistive heating, CR discharge, and wave heating) of CRs can efficiently heat the IGM remains an open question and should be addressed in the future.

On the other hand, gases inside low-mass halos could cool down more rapidly and form galaxies and stars. Accretion shocks around galaxies could accelerate CRs. In addition, supernova explosions after the death of these stars generate shocks and could accelerate CRs. The maximum energy of CRs in these systems and whether CRs can escape from there are still unknown. This issue will be addressed in future works.

\section{Acknowledgments}
This work is supported by JSPS KAKENHI Grant Number JP25K00999 and JP26H00825.

\bibliographystyle{plainnat}
\bibliography{reference}

\end{document}